\documentclass[conference]{IEEEtran}
\IEEEoverridecommandlockouts

\usepackage{cite}
\usepackage{array}
\usepackage{amsmath,amssymb,amsfonts}
\usepackage{graphicx}
\usepackage{algorithm}
\usepackage{algpseudocode}
\usepackage{textcomp}
\usepackage{xcolor}
\usepackage{colortbl}
\usepackage{arydshln}
\usepackage{tabularx}
\usepackage{booktabs}
\usepackage{multirow}
\usepackage{threeparttable}
\usepackage{siunitx}
\usepackage{xurl}
\usepackage{makecell}
\usepackage[hidelinks]{hyperref}

\definecolor{oursgray}{RGB}{242,242,242}

\newcolumntype{Y}{>{\centering\arraybackslash}X}

\begin{document}
\bstctlcite{BSTcontrol}
\title{DeltaFlow: Extending Systolic Arrays from \\GEMM to Gated DeltaNet Attention}

\author{\normalsize
Shaowei Gu\textsuperscript{*1,2,3} \enspace
Qinyan Zhang\textsuperscript{*4} \enspace
Xuerui Qiu\textsuperscript{1,2,3} \enspace
Jiabo Tong\textsuperscript{1,2,3} \enspace
Anjie Hu\textsuperscript{3,5} \enspace
Yu Shi\textsuperscript{3} \enspace
Bo Xu\textsuperscript{1$\dagger$} \enspace
Guoqi Li\textsuperscript{1$\dagger$}\\
$^1$ Institute of Automation, Chinese Academy of Sciences\\
$^2$ School of Future Technology, University of Chinese Academy of Sciences, \quad
$^3$ Zhongguancun Academy\\
$^4$ School of Integrated Circuits, Huazhong University of Science and Technology, \quad
$^5$ Beihang University\\
$^1$\{gushaowei2024, qiuxuerui2024, tongjiabo2025, xubo, guoqi.li\}@ia.ac.cn\\
$^3$ shiyu@bza.edu.cn, \quad
$^4$ m202571547@hust.edu.cn, \quad
$^5$ anjiehu@buaa.edu.cn
\thanks{*Equal contribution. $\dagger$Corresponding authors.}
}

\AddToHookNext{shipout/foreground}{\put(0.5\paperwidth,-0.45in){\makebox[0pt]{\parbox{0.8\paperwidth}{\centering\footnotesize This work has been submitted to the IEEE for possible publication. Copyright may be transferred without notice, after which this version may no longer be accessible.}}}}

\maketitle

\begin{abstract}

Gated DeltaNet (GDN) offers attention with linear computational complexity for long-context models, but dependencies in its chunkwise parallel computation limit hardware efficiency. We present DeltaFlow, an accelerator that extends a systolic architecture for general matrix multiplication (GEMM) to GDN. DeltaFlow combines hardware support for dependent operations and local reuse of state and intermediates with scheduling that interleaves state-independent next-chunk computations with current-chunk execution, reducing repeated data accesses and execution bubbles. Register-transfer-level (RTL) simulation yields 38.4\% average end-to-end effective compute utilization for GDN, corresponding to 2.80$\times$ and 10.38$\times$ the utilization of optimized NVIDIA A100 and TPU v6e baselines, respectively. The same architecture achieves up to 89.0\% compute utilization for GEMM. The RTL, software stack, and synthesis flow are available as open source at \url{https://github.com/PercyHayes/DeltaFlow}.

\end{abstract}


\section{Introduction}
\label{sec:intro}

As large language models process longer contexts, softmax attention becomes increasingly expensive due to its quadratic computational complexity and growing KV cache~\cite{vaswani2023attention}~\cite{sun2025speed}. Gated DeltaNet (GDN), which combines adaptive forgetting with delta-rule updates~\cite{Widrow1988deltarule} in a fixed-size state to improve memory retention and retrieval~\cite{yang2025gdn}~\cite{yang2024delta}, has attracted growing interest as an alternative with $O(n)$ computational complexity in context length. GDN and its variants have been adopted in frontier models: Qwen3.5~\cite{qwen35_model} uses GDN, while Kimi K3~\cite{kimiteam2026kimik3} uses Kimi Delta Attention (KDA)~\cite{kimiteam2025KDA}, a GDN variant.

Lower computational complexity, however, does not automatically translate into efficient hardware execution. Existing chunkwise formulations have accelerated GDN on GPUs by reorganizing groups of token updates into matrix computations~\cite{yang2024fla}~\cite{flashqla2025}. Although this exposes matrix parallelism, resolving causal interactions within each chunk involves a lower-triangular solve, while state-dependent computations rely on the state produced by the preceding chunk~\cite{yang2025gdn}. Executing these dependent computations as separate stages can introduce waiting and repeated accesses to shared data, limiting sustained computation and data reuse on hardware optimized for general matrix multiplication (GEMM).  Our measurements of optimized GPU and TPU implementations~\cite{yang2024fla}~\cite{tpuinference} show low end-to-end effective compute utilization.

We observe that input-dependent preparation can proceed before the incoming state is available, while state-dependent computations share state and intermediates~\cite{yang2025gdn}. These properties motivate a strategy that keeps shared data local and interleaves next-chunk preparation with current-chunk computation. To realize this, we propose \textbf{\textit{DeltaFlow}}, an accelerator that integrates hardware support for dependent operations with computation mapping and cross-chunk scheduling.

DeltaFlow extends a GEMM-oriented systolic architecture~\cite{kung1982systolic} to GDN attention, with shared compute fabric and on-chip memory. RTL simulation yields 38.4\% average end-to-end effective compute utilization for GDN, corresponding to 2.80$\times$ and 10.38$\times$ that of the GPU and TPU baselines, respectively. The same hardware achieves up to 89.0\% GEMM utilization. Synthesis at 7~nm yields an area of 11.12\,mm$^2$ at 1~GHz. Our contributions are as follows:

\begin{itemize}
\item We design a shared systolic architecture and computation mapping that extend GEMM-oriented hardware to GDN, enabling local result forwarding while preserving partial sums during interleaved execution.
\item We develop a scheduling strategy that organizes current-chunk computations around shared state and intermediates for local reuse, with next-chunk input-dependent preparation interleaved to reduce execution bubbles.
\end{itemize}

\section{Preliminaries And Motivation}
\label{sec:motivation}

\subsection{Gated DeltaNet Attention}
\label{subsec:gdn_attention}

Gated DeltaNet (GDN)~\cite{yang2025gdn} combines the delta rule~\cite{Widrow1988deltarule} with a data-dependent decay gate to maintain a fixed-size matrix state. For one attention head, let $\mathbf{q}_t,\mathbf{k}_t\in\mathbb{R}^{d_k}$ and $\mathbf{v}_t\in\mathbb{R}^{d_v}$ denote the query, key, and value vectors, and let $\mathbf{H}_t\in\mathbb{R}^{d_k\times d_v}$ be the state after token $t$. The recurrent update is

\begin{equation}
    \mathbf{H}_t = \alpha_t\mathbf{H}_{t-1} + \beta_t\mathbf{k}_t\left(\mathbf{v}_t-\alpha_t\mathbf{H}_{t-1}^\top \mathbf{k}_t\right)^\top,
    \label{eq:gdn_recurrence}
\end{equation}
where $\alpha_t$ controls state decay and $\beta_t$ sets the update strength. After decay, the delta rule corrects the association for $\mathbf{k}_t$ using the difference between the incoming value and the value retrieved from the state. The output $\mathbf{o}_t=\mathbf{H}_t^{\mathsf T}\mathbf{q}_t$ is computed from the updated state for token-by-token decoding.

For parallel execution, Gated DeltaNet admits a chunkwise formulation that groups $C$ consecutive tokens into $\mathbf{Q},\mathbf{K}\in\mathbb{R}^{C\times d_k}$ and $\mathbf{V}\in\mathbb{R}^{C\times d_v}$~\cite{yang2024delta}~\cite{yang2024fla}. Let $\mathbf{H}_{\mathrm{in}}$ and $\mathbf{H}_{\mathrm{out}}$ denote the states at the chunk boundaries. Define $p_i=\prod_{j=1}^{i}\alpha_j$, $\mathbf{B}=\operatorname{diag}(\beta_1,\ldots,\beta_C)$, and $\mathbf{D}=\operatorname{diag}(p_1,\ldots,p_C)$, with $\bar{\mathbf{Q}}=\mathbf{D}\mathbf{Q}$ and $\bar{\mathbf{K}}=\mathbf{D}\mathbf{K}$. The chunk computation is
\begin{equation}
    \begin{aligned}
    \mathbf{A}[\mathbf{U}\;\mathbf{W}] &= [\mathbf{B}\mathbf{V}\;\mathbf{B}\bar{\mathbf{K}}],\\
    \mathbf{E} &= \mathbf{U}-\mathbf{W}\mathbf{H}_{\mathrm{in}},\qquad \mathbf{Z}=\bar{\mathbf{Q}}\mathbf{H}_{\mathrm{in}},\\
    \mathbf{H}_{\mathrm{out}} &= p_C\mathbf{H}_{\mathrm{in}}+\mathbf{N}\mathbf{E},\qquad \mathbf{O}=\mathbf{Z}+\mathbf{M}\mathbf{E}.
    \end{aligned}
    \label{eq:gdn_chunk}
\end{equation}

To capture the causal interactions within a chunk, define $G_{ij}=\prod_{\ell=j+1}^{i}\alpha_\ell$ for $i\geq j$, with $G_{ij}=0$ otherwise and $G_{ii}=1$. The coefficient matrices are
\begin{equation}
    \begin{aligned}
    \mathbf{A} &= \mathbf{I}+\operatorname{strictLower}\!\left(\mathbf{B}(\mathbf{G}\odot\mathbf{K}\mathbf{K}^{\mathsf T})\right),\\
    \mathbf{M} &= \operatorname{tril}\!\left(\mathbf{G}\odot\mathbf{Q}\mathbf{K}^{\mathsf T}\right),\\
    \mathbf{N} &= \mathbf{K}^{\mathsf T}\operatorname{diag}(G_{C,1},\ldots,G_{C,C}),
    \end{aligned}
    \label{eq:gdn_coefficients}
\end{equation}

where $\odot$ denotes elementwise multiplication, and the operators $\operatorname{strictLower}(\cdot)$ and $\operatorname{tril}(\cdot)$ select the strictly lower-triangular and lower-triangular entries, respectively. Matrix $\mathbf{A}$ captures the causal dependencies among delta-rule updates, while $\mathbf{M}$ and $\mathbf{N}$ accumulate their contributions to the chunk outputs and outgoing state. Solving the unit lower-triangular system produces $\mathbf{U}\in\mathbb{R}^{C\times d_v}$ and $\mathbf{W}\in\mathbb{R}^{C\times d_k}$ from the chunk inputs. $\mathbf{E}$ contains values corrected using the incoming state $\mathbf{H}_{\mathrm{in}}$, while $\mathbf{Z}$ gives its direct contribution to outputs $\mathbf{O}\in\mathbb{R}^{C\times d_v}$. $\mathbf{H}_{\mathrm{out}}$ is passed to the next chunk.

\begin{figure}[t]
    \centering
    \setlength{\abovecaptionskip}{4pt}
    \includegraphics[width=1\linewidth]{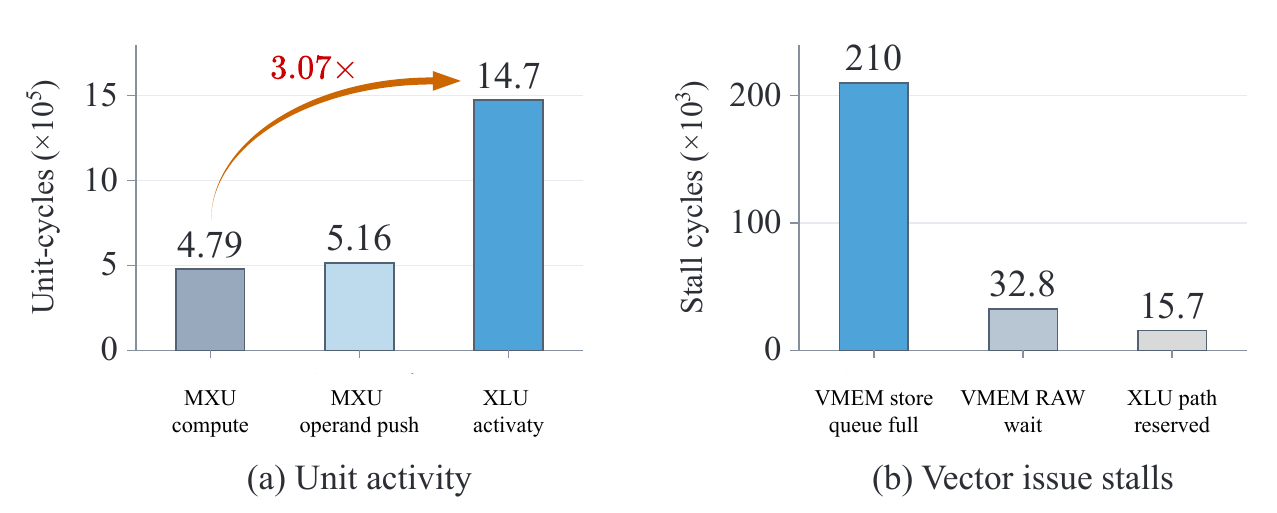}
    \caption{TPU v6e GDN profile at sequence length $L=2048$ and chunk size $C=64$. (a) Accumulated unit-cycles. (b) Vector issue stalls excluding synchronization. MXU, XLU, VMEM, and RAW denote matrix-multiply unit, cross-lane unit, vector memory, and read-after-write, respectively.}
    \label{fig:tpu_profiling}
\end{figure}

\subsection{Hardware Execution Challenges}
\label{subsec:execution_challenges}

Systolic arrays are highly efficient for GEMM due to their regular dataflow and operand reuse~\cite{kung1982systolic}~\cite{jouppi2017indatacenter}. In GDN's chunkwise parallel computation, however, the triangular solve and cross-chunk state dependencies complicate continuous execution of matrix operations~\cite{yang2025gdn}. The TPU profile in Fig.~\ref{fig:tpu_profiling}(a) shows substantially more cross-lane activity than matrix-multiplication activity, while Fig.~\ref{fig:tpu_profiling}(b) reveals vector instruction issue stalls related to on-chip memory accesses. TPU v6e's end-to-end effective compute utilization remains below $4\%$ (Section~\ref{sec:evaluation}), underscoring the difficulty of exploiting this chunkwise parallelism efficiently.

FSA improves FlashAttention utilization through fine-grained operation fusion~\cite{lin2025FSA}~\cite{dao2022flashattention}. Applying this principle to chunkwise GDN involves coordinating local data reuse with state availability across chunks. In Eq.~\eqref{eq:gdn_chunk}, separate $\mathbf{E}/\mathbf{Z}$ computations can repeat reads of $\mathbf{H}_{\mathrm{in}}$, while writing $\mathbf{Z}$ to memory before forming $\mathbf{O}$ adds intermediate traffic. Waiting for $\mathbf{H}_{\mathrm{out}}$ before starting the next chunk also delays state-independent $\mathbf{U}/\mathbf{W}$ preparation. Coordinating local reuse with independent work across chunks is therefore a joint architectural and scheduling challenge.

\section{DeltaFlow Design}

\begin{figure*}[t]
    \centering
    \setlength{\abovecaptionskip}{4pt}
    \includegraphics[width=0.98\linewidth]{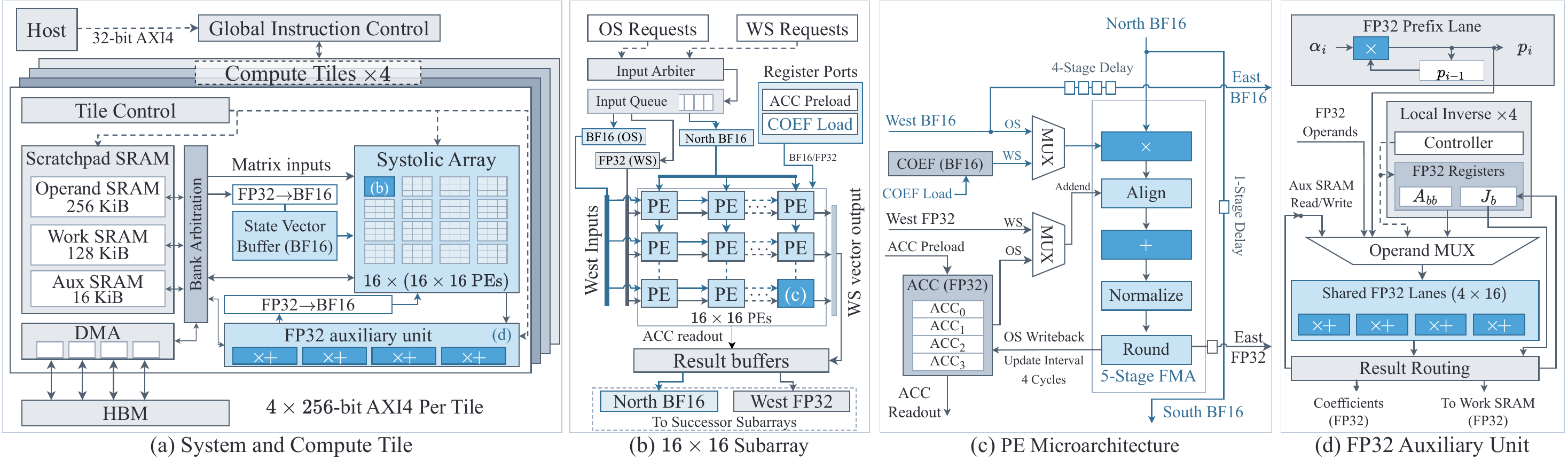}
    \caption{DeltaFlow architecture.}
    \label{fig:architecture}
\end{figure*}

\subsection{Architecture}
\label{subsec:deltaflow_architecture}

DeltaFlow is a programmable accelerator that extends a GEMM-oriented systolic architecture~\cite{kung1982systolic} to GDN. As illustrated in Fig.~\ref{fig:architecture}(a), a shared instruction queue dispatches host instructions to four identical compute tiles. Each tile integrates a $64\times64$ systolic compute fabric logically partitioned into sixteen $16\times16$ subarrays with local control, alongside an FP32 auxiliary unit. These resources share a banked scratchpad comprising 256~KiB Operand SRAM for matrix inputs and GDN outputs, 128~KiB Work SRAM for intermediates and resident FP32 state, and 16~KiB Aux SRAM for on-chip FP32 gate products. Each tile accesses HBM through four independent DMA channels, each with a 256-bit AXI4 data port. Bank arbitration coordinates compute and DMA accesses to Operand and Work SRAM.

Fig.~\ref{fig:architecture}(b) and (c) detail the subarray and processing element (PE). The PE supports output-stationary (OS) and weight-stationary (WS) execution~\cite{Genc2021Gemmini} on a 5-stage fused multiply-add (FMA) pipeline with BF16 multiplication and FP32 accumulation. Each PE contains a BF16 coefficient register (COEF) for WS and four FP32 accumulation registers (ACC0--ACC3) for OS. WS uses COEF and forwards the FP32 partial sum east, leaving the OS partial sums in ACC unchanged. OS requests that update the same ACC are issued at least four enabled cycles apart. Interleaving ready requests to ACC0--ACC3 can sustain one FMA operation per enabled cycle.


The subarray interfaces in Fig.~\ref{fig:architecture}(b) support reuse of intermediate results between dependent computations. ACC preload can initialize a new accumulation from an existing result, while local result buffers forward completed values to successor subarrays without SRAM writeback for these handoffs. For state operands, the state vector buffer in Fig.~\ref{fig:architecture}(a) supplies the same fetched state slices to multiple computations. The control logic checks coefficient and accumulator availability and result-buffer capacity before admitting requests.

The auxiliary unit in Fig.~\ref{fig:architecture}(d) shares four groups of 16 FP32 FMA lanes among gate processing, local triangular inversion, and FP32 state updates. Each of the four local inverse controllers holds its coefficients and inverse results in dedicated FP32 registers and accesses the shared lanes through operand selection and result routing. A separate scalar lane computes gate prefix products.

\subsection{Computation Mapping}
\label{subsec:deltaflow_mapping}

\begin{figure}
    \centering
    \setlength{\abovecaptionskip}{4pt}
    \includegraphics[width=0.95\linewidth]{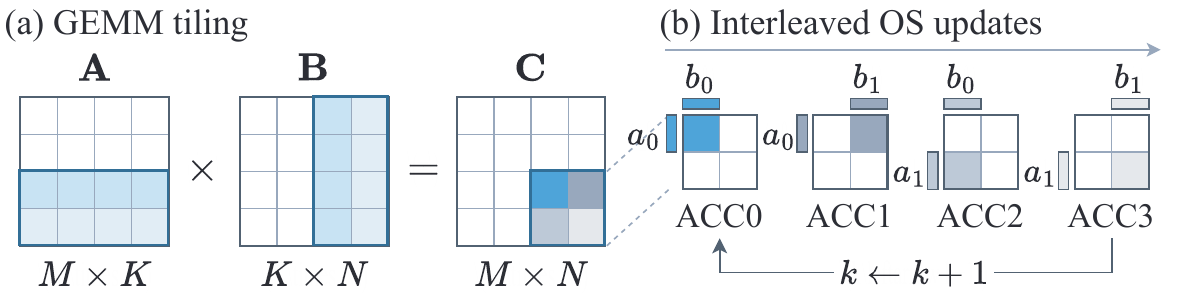}
    \caption{GEMM tiling and interleaved OS updates. The highlighted input regions define a $128\times128$ output region comprising four $64\times64$ blocks.}
    \label{fig:gemm_tiling}
\end{figure}

\noindent\textbf{\textit{GEMM}} uses OS mode, with the four tiles processing independent output regions. Within each tile, the subarrays are logically organized as a $4\times4$ group to jointly compute $64\times64$ output blocks, while accumulations of four such blocks are interleaved across ACC0--ACC3 to cover a $128\times128$ output region, as illustrated in Fig.~\ref{fig:gemm_tiling}. Partial sums stay in ACC until the accumulation completes, then are written to memory.

\noindent\textbf{\textit{Chunkwise GDN.}} The subarrays compute $\mathbf{K}\mathbf{K}^{\mathsf T}$ and $\mathbf{Q}\mathbf{K}^{\mathsf T}$ in OS mode, while the auxiliary unit applies gate products and $\beta$ scaling. To execute the triangular solve in Eq.~\eqref{eq:gdn_chunk}, we partition its coefficient matrix $\mathbf{A}$ into $16\times16$ blocks. With $\mathbf{X}=[\mathbf{U}\;\mathbf{W}]$ and $\mathbf{R}=[\mathbf{B}\mathbf{V}\;\mathbf{B}\bar{\mathbf{K}}]$, block forward substitution computes
\begin{equation}
    \mathbf{X}_b=\mathbf{J}_b\Bigl(\mathbf{R}_b-\sum_{j<b}\mathbf{A}_{bj}\mathbf{X}_j\Bigr),\qquad \mathbf{J}_b=\mathbf{A}_{bb}^{-1}.
    \label{eq:deltaflow_block_solve}
\end{equation}

\begin{figure}[t]
    \centering
    \setlength{\abovecaptionskip}{4pt}
    \includegraphics[width=0.95\linewidth]{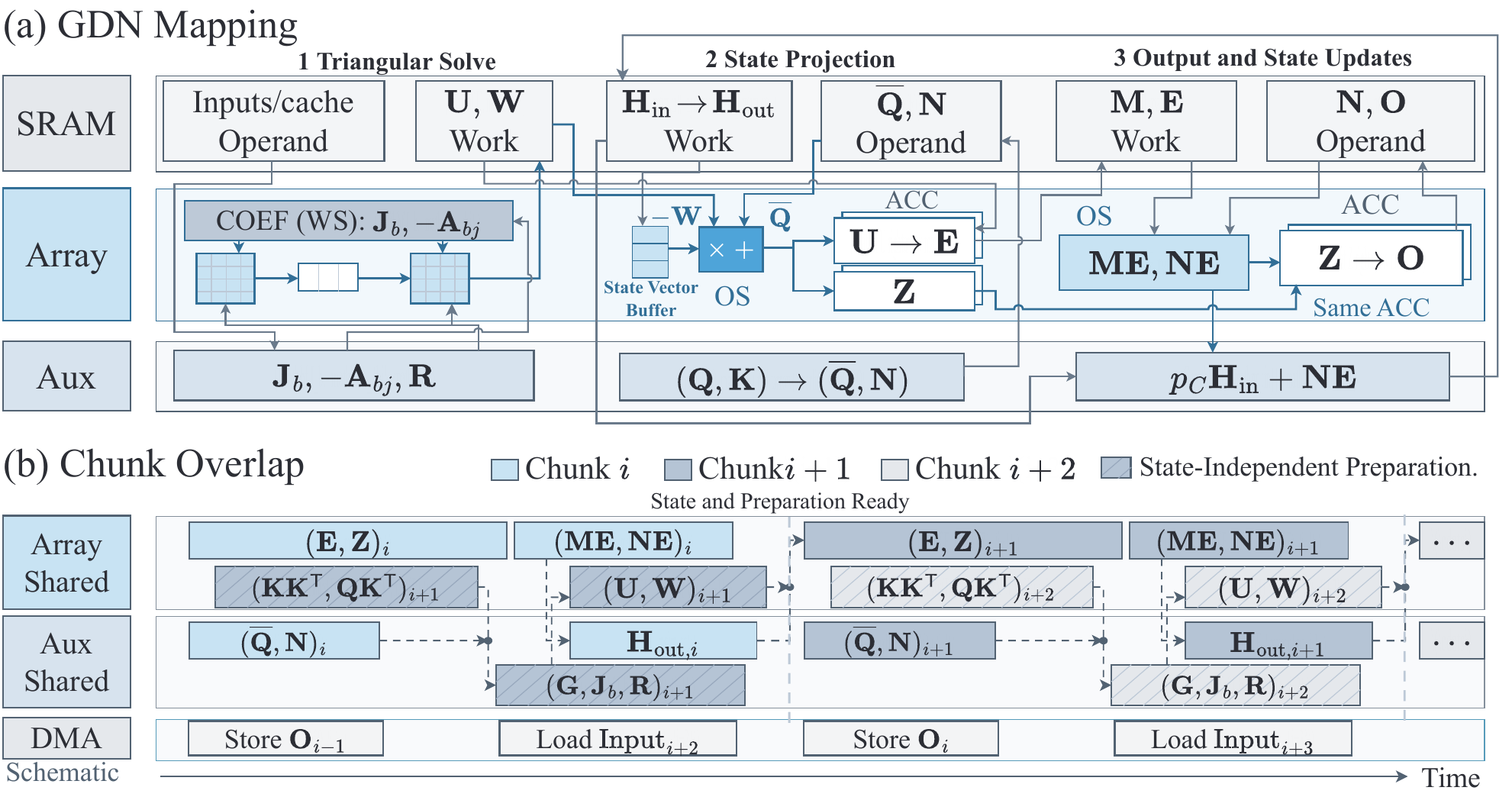}
    \caption{GDN computation mapping and scheduling. (a) Resource mapping and data reuse. (b) Schematic cross-chunk scheduling.}
    \label{fig:gdn_mapping_scheduling}
\end{figure}

Each $\mathbf{J}_b$ is computed by the auxiliary unit in FP32, then converted to BF16 along with $-\mathbf{A}_{bj}$ and loaded into COEF for WS execution, as illustrated in Fig.~\ref{fig:gdn_mapping_scheduling}(a). The subarrays reuse these coefficients across the columns of $\mathbf{X}$ to compute $\mathbf{U}$ and $\mathbf{W}$ without materializing the full $\mathbf{A}^{-1}$. During the solve, local result buffers forward intermediate results to successor subarrays, avoiding SRAM writeback between dependent blocks.

As the required $\mathbf{U}/\mathbf{W}$ data become available, the array computes $\mathbf{E}$ and $\mathbf{Z}$ in OS mode, with $\mathbf{U}$ initializing the ACC registers for $\mathbf{E}$. Their accumulations are interleaved across ACC0--ACC3, while the state vector buffer supplies the same fetched state vectors to both computations, reducing repeated reads of $\mathbf{H}_{\mathrm{in}}$ from Work SRAM.

The resulting $\mathbf{E}$ is written once to Work SRAM and reused in the OS products $\mathbf{M}\mathbf{E}$ and $\mathbf{N}\mathbf{E}$. To form $\mathbf{O}$, the array accumulates $\mathbf{M}\mathbf{E}$ directly into the ACC registers holding $\mathbf{Z}$, avoiding writeback of $\mathbf{Z}$ to SRAM. The auxiliary unit combines the array-computed $\mathbf{N}\mathbf{E}$ with $p_C\mathbf{H}_{\mathrm{in}}$ in FP32 to obtain $\mathbf{H}_{\mathrm{out}}$, which stays in Work SRAM for the next chunk.

\subsection{Execution Scheduling}
\label{subsec:deltaflow_scheduling}

We interleave the state-independent preparation of chunk $i+1$ with the computations of chunk $i$ to reduce execution bubbles, as shown in Fig.~\ref{fig:gdn_mapping_scheduling}(b). During chunk $i$'s OS computations of $\mathbf{M}\mathbf{E}$ and $\mathbf{N}\mathbf{E}$, ready current-chunk operations have priority on each subarray. When no such operation can be issued, the same subarray issues a ready WS operation for chunk $i+1$'s $\mathbf{U}/\mathbf{W}$ solve. The auxiliary unit also interleaves next-chunk preparation with current FP32 state updates. Chunk $i+1$ starts its $\mathbf{E}$ and $\mathbf{Z}$ computations once its preparation and chunk $i$'s full state update are complete.

Both GEMM and GDN use double buffering in Operand SRAM to overlap DMA transfers with computation. For GEMM, subsequent operand blocks are loaded while the current blocks are processed. For GDN, the alternate SRAM region receives prefetched inputs for later chunks during current-chunk computation. Completed chunk outputs $\mathbf{O}$ are written to HBM. Each tile processes one head's sequence at a time, keeping its FP32 state in Work SRAM across chunks.

We implement a lightweight Python \textbf{\textit{software stack}} that compiles GEMM and GDN workloads into DeltaFlow instructions. The compiler uses tiling and padding to handle irregular matrix dimensions and supports different head counts and sequence lengths of GDN. Through this stack, we extend GDN support beyond chunkwise execution to recurrent decoding and ReplaySSM-style replay for speculative decoding ~\cite{liou2026replayssm}.

\section{Evaluation And Results}
\label{sec:evaluation}

\begin{figure}[t]
    \centering
    \setlength{\abovecaptionskip}{4pt}
    \includegraphics[width=0.9\linewidth]{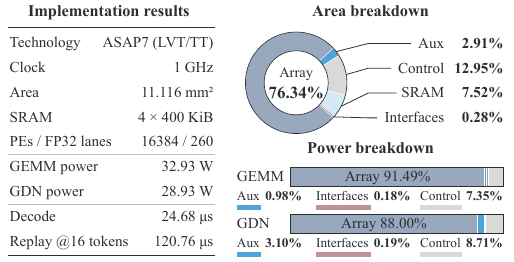}
    \caption{Implementation results and area/power breakdown. Reported power excludes SRAM macro read/write and leakage power.}
    \label{fig:ppa}
\end{figure}

\begin{table}[t]
\centering
\caption{Hardware Specifications of Related Accelerators.}

\label{tab:hardware_specs}

\scriptsize
\setlength{\tabcolsep}{1.2pt}
\renewcommand{\arraystretch}{1.18}
\setlength{\extrarowheight}{0.8pt}

\setlength{\dashlinedash}{0.35pt}
\setlength{\dashlinegap}{0.8pt}
\setlength{\arrayrulewidth}{0.4pt}

\begin{tabular}{@{}>{\centering\arraybackslash}m{1.55cm}|>{\centering\arraybackslash}m{1.325cm}|>{\centering\arraybackslash}m{1.325cm}|>{\centering\arraybackslash}m{1.325cm}|>{\centering\arraybackslash}m{1.325cm}|>{\centering\arraybackslash}m{1.325cm}@{}}
\hline
\textbf{Accelerator} & \makecell[c]{\textbf{NVIDIA}\\\textbf{A100}} & \textbf{TPU v6e} & \textbf{HLX~\cite{jung2025HLX}\textsuperscript{b}} & \textbf{FSA~\cite{lin2025FSA}} & \cellcolor[gray]{0.94}\textbf{Ours} \\
\hline
Technology & \makecell[c]{7 nm\\Silicon} & \makecell[c]{N/D\\Silicon} & \makecell[c]{7 nm\\Synth.} & \makecell[c]{16 nm\\Synth.} & \cellcolor[gray]{0.94}\makecell[c]{7 nm\\Synth.} \\
\hdashline
\makecell[c]{Compute\\Fabric} & \makecell[c]{Tensor\\Core} & \makecell[c]{Systolic\\MXU} & URSC & \makecell[c]{Systolic\\Array} & \cellcolor[gray]{0.94}\makecell[c]{Systolic\\Array} \\
\hdashline
\makecell[c]{Compute\\Organization} & 108 SMs & \makecell[c]{2 MXUs\\256$\times$256} & \makecell[c]{30\\URSCs} & \makecell[c]{1 SA\\128$\times$128} & \cellcolor[gray]{0.94}\makecell[c]{4 SAs\\64$\times$64} \\
\hdashline
Precision & BF16 & BF16 & FP16 & FP16 & \cellcolor[gray]{0.94}BF16 \\
\hdashline
TFLOPs/s & 312 & 918\textsuperscript{a} & 307.2 & 32.77 & \cellcolor[gray]{0.94}32.77 \\
\hdashline
\makecell[c]{Frequency\\(GHz)} & 1.41 & 1.75\textsuperscript{a} & 0.625 & 1.0 & \cellcolor[gray]{0.94}1.0 \\
\hdashline
\makecell[c]{Reported\\Area (mm$^2$)} & 826 & N/D & 83.9 & 19.77\textsuperscript{c} & \cellcolor[gray]{0.94}11.12 \\
\hdashline
\makecell[c]{Peak BW\\(GB/s)} & 1935 & 1638 & 1935 & 512 & \cellcolor[gray]{0.94}512 \\
\hline
\end{tabular}

\vspace{2pt}
\parbox{\columnwidth}{
\scriptsize
\textsuperscript{a}  TPU v6e peak BF16 throughput is taken from Google's specification~\cite{google_tpu_v6e}. Itsfrequency is inferred from reverse engineering of the public \texttt{libtpu} binary.\\
\textsuperscript{b} HLX$^{30}$ comprises 30 Unified Reconfigurable Streamlined Cores (URSCs); The RTL is synthesized at 14 nm, with area scaled to 7 nm and BW matched to A100.\\
\textsuperscript{c} FSA area includes the synthesized systolic array only; SRAM and DMA are excluded.
}
\end{table}

\subsection{Experiment Setup}
\label{subsec:setup}

DeltaFlow's open-source RTL is implemented in Chisel~\cite{Bachrach2012chisel} and integrated with Chipyard~\cite{Amid2020chipyard}.
Designs are synthesized with Yosys~\cite{Yosys} using the ASAP7 7-nm LVT standard-cell library~\cite{clark2016asap7}~\cite{vashishtha2017asap7}, while SRAMs are instantiated as compiled macros characterized by compiler-generated Liberty and LEF models. We use Verilator~\cite{verilator} for functional evaluation and switching-activity collection, and OpenSTA~\cite{opensta} for timing and power analysis. RTL simulations use a custom AXI4 external-memory model with response delays and periodic channel stalls. End-to-end latency includes DMA transfers and SRAM arbitration. Fig.~\ref{fig:ppa} reports implementation results and area/power breakdown, while Table~\ref{tab:hardware_specs} lists related accelerator specifications. Unless otherwise specified, GDN tests use 32 heads, $d_k=d_v=128$, and 64-token chunks, corresponding to the expanded GDN attention core in Qwen3.5-9B~\cite{qwen35_model}.

For chunkwise GDN, the reference matrix-product FLOP count for Eqs.~\eqref{eq:gdn_chunk} and~\eqref{eq:gdn_coefficients} is $F_{\mathrm{ref}}=BLH(6D^2+6CD)$, where $B$, $H$, $L$, and $C$ denote batch size, head count, sequence length, and chunk size, respectively, and $D=d_k=d_v$. End-to-end effective compute utilization is $\eta=F_{\mathrm{ref}}/(P_{\mathrm{BF16}}T_{\mathrm{e2e}})$, where $P_{\mathrm{BF16}}$ is peak BF16 throughput of each platform and $T_{\mathrm{e2e}}$ is the latency of the GDN attention core, including computation and memory transfers.

\begin{figure}[t]
    \centering
    \setlength{\abovecaptionskip}{4pt}
    \includegraphics[width=0.9\linewidth]{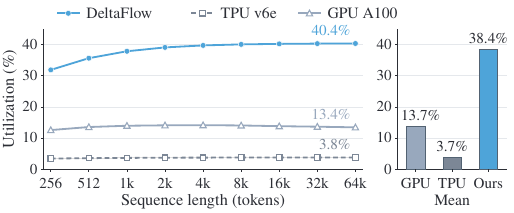}
    \caption{End-to-end effective compute utilization comparison.}
    \label{fig:comparison}
    
\end{figure}

\begin{figure}[t]
    \centering
    \setlength{\abovecaptionskip}{4pt}
    \includegraphics[width=0.9\linewidth]{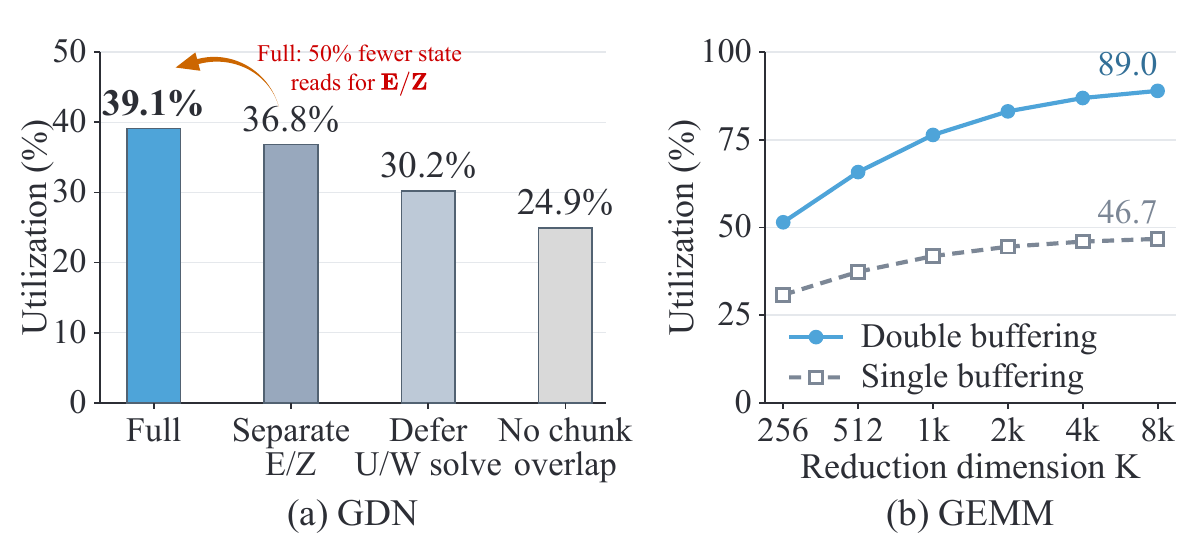}
    \caption{Ablation results. (a) GDN at $L=2048$: `Defer U/W solve' overlaps matrix products and coefficient preparation but defers the solve. `No chunk overlap' defers all next-chunk computation. DMA buffering is unchanged. (b) GEMM utilization with output dimensions fixed at $M=N=512$.}
    \label{fig:ablation}
\end{figure}

\subsection{Efficiency And Comparison}
\label{subsec:efficiency}

We compare DeltaFlow's end-to-end effective compute utilization with that of FLA~\cite{yang2024fla} on an NVIDIA A100 and TPU-Inference~\cite{tpuinference} on a TPU v6e. DeltaFlow distributes heads across four tiles at $B=1$. For each sequence length, we report each baseline's maximum utilization over $B=1$--$64$. Fig.~\ref{fig:comparison} shows 38.4\% average end-to-end effective compute utilization for DeltaFlow, corresponding to $2.80\times$ and $10.38\times$ the average utilization of the GPU and TPU baselines, respectively.

DeltaFlow uses EasyFloat arithmetic~\cite{easyfloat} with simplified rounding. Using multiple random inputs with $L=256$--$64\mathrm{k}$, we compute relative $\ell_2$ errors against FLA over complete tensors. The maximum errors are 0.409\% for $\mathbf{O}$ and 0.453\% for the final $\mathbf{H}_{\mathrm{out}}$.

\subsection{Ablation Study}
\label{subsec:Ablation}

Fig.~\ref{fig:ablation}(a) shows that, at $L=2048$, advancing the next chunk's $\mathbf{U}/\mathbf{W}$ solve raises GDN utilization from 30.2\% to 39.1\%, with matrix products and coefficient preparation overlapped in both cases. Joint $\mathbf{E}/\mathbf{Z}$ execution raises utilization from 36.8\% to 39.1\% through shared state reads. For GEMM, Operand SRAM double buffering raises utilization from 46.7\% to 89.0\% at $K=8192$, as shown in Fig.~\ref{fig:ablation}(b).

\section{Conclusion}
\label{sec:conclusion}

We presented DeltaFlow, a programmable systolic accelerator for GDN and GEMM. Its evaluation shows that coordinating data reuse and cross-chunk execution can improve GDN utilization while preserving efficient GEMM execution on shared hardware.

%

\bibliographystyle{IEEEtran}
\bibliography{myIEEE,reference}

\end{document}